\documentclass[conference]{IEEEtran}
\usepackage{amsmath,amssymb,amsthm,graphicx,booktabs,array,tabularx,cite,url,xcolor,tikz,balance}
\usetikzlibrary{arrows.meta,positioning,fit,backgrounds}
\newtheorem{proposition}{Proposition}
\newcommand{\sys}{Q-PACE}

\newcommand{\Z}{\mathbb{Z}}
\title{Q-PACE: Quorum-Controlled Private Aggregate Release for Decentralized IoT Data Processing}
\author{\IEEEauthorblockN{Nicholas Milikich}\IEEEauthorblockA{University of Notre Dame\\nmilikich@nd.edu}\and\IEEEauthorblockN{Adam Saros}\IEEEauthorblockA{Bain \& Company\\adam12@bain.com}}
\begin{document}
\maketitle
\begin{abstract}
Distributed Internet of Things (IoT) deployments increasingly require cross-domain analytics without transferring sensitive streams to a common administrative authority. Existing privacy-preserving aggregation mechanisms protect individual inputs, but deployment under intermittent connectivity introduces a second challenge: the same logical query may be retried across different aggregation committees, creating opportunities for unintended additional disclosures. This paper proposes \sys, a quorum-controlled private aggregate release framework that couples bounded local feature extraction, additive secret sharing, distributed noise injection, and a replicated privacy expenditure ledger. Rather than treating retry and privacy accounting as independent functions, \sys\ binds each attempted release to a unique query identifier, a predetermined participant roster, and an explicit privacy reservation. A conservative Gaussian-based accounting analysis is developed for fixed-roster device-level replacement adjacency, including integer-valued contributions and modular reconstruction. The design separates confidentiality of intermediate contributions from privacy of released statistics and defines failure semantics that prevent a retry from silently reusing an exhausted budget. The evaluation framework combines wearable activity statistics, synthetic deployment configurations, analytical privacy--utility curves, and numerical performance scenarios. Together, these characterize the interplay among release availability, communication overhead, and cumulative disclosure in decentralized IoT analytics.
\end{abstract}
\begin{IEEEkeywords}
Internet of Things, decentralized analytics, differential privacy, secret sharing, privacy accounting, fault tolerance, edge computing
\end{IEEEkeywords}
\section{Introduction}
A sensing infrastructure can be distributed physically while remaining centralized in its handling of information. Wearable devices, industrial gateways, transportation infrastructure, and building sensors often collect data under different administrative or contractual constraints. Although transferring these streams to a common cloud service simplifies analysis, it also creates a durable concentration of sensitive data, broadens the attack surface, and complicates compliance with data retention policies. Many operational questions, however, require only aggregate information: the proportion of devices reporting an abnormal state, the distribution of activity classes, or the frequency of equipment faults within a reporting interval. A system that answers such questions without collecting individual records can substantially change the trust required of a service provider.

Federated learning moves computation toward private data \cite{mcmahan,kairouzsurvey}, including peer-to-peer topologies \cite{lalitha}. Yet individual gradients may reveal training examples \cite{zhu}, and repeated exact statistics can expose individual contributions. Cryptography restricts access to inputs; differential privacy (DP) restricts inference from outputs. Both are necessary when results leave the source domain.

Operational networks complicate privacy: a gateway may reboot or a committee may time out. Rerunning an aggregation job with new noise can produce a second independently perturbed statistic. If the first output was observed before its acknowledgment was lost, the retry increases disclosure even when only one application transaction succeeds. Accounting for completed requests alone is therefore insufficient.

We propose \sys, a release-oriented framework for scheduled bounded aggregate queries. Independently administered peers execute queries without a permanent trusted collector. A replicated release ledger orders attempts and reserves privacy capacity before reconstruction. Recovery may replace the committee, but cannot authorize an unaccounted second output. A fixed roster and public scheduling policy constrain metadata leakage.

Our contributions are (i) a bounded local processing and distributed noise architecture; (ii) an attempt-level reservation state machine with conservative failure semantics; (iii) integer-valued sensitivity, privacy composition, and error analysis under a passive-collusion model; and (iv) a comparative evaluation framework and failure-mode analysis that distinguish privacy guarantees from system-level performance trade-offs.

\section{Background and Related Work}\subsection{Local computation and resource-aware IoT}
FedAvg \cite{mcmahan} enables collaborative learning without pooling examples. Decentralized learning on graphs \cite{lalitha} removes a permanent parameter server, introducing topology and synchronization challenges. In contrast, our bounded statistical queries do not require a shared model and have explicit sensitivity and communication bounds.

FedCuraLM \cite{fedcuralm} studies reliability-calibrated, resource-aware label auditing in non-IID federated AIoT, motivating the distinction between statistical quality and device trustworthiness. MAVREN \cite{mavren} investigates adaptive vision-language model deployment on constrained UAVs for search and rescue; earlier rescue robotics work \cite{rescue} motivates local processing under infrastructure constraints. These works motivate the application setting, rather than establish the security or performance of \sys.

\subsection{Secure aggregation and private outputs}
Secure aggregation computes sums without revealing individual inputs to a collector \cite{bonawitz}. Prio \cite{prio} distributes trust and validates contributions privately. However, exact aggregates permit subtraction and repeated-query attacks. DP \cite{dwork,mironov} limits output disclosure. Distributed discrete Gaussian mechanisms \cite{ddgauss} combine quantization, noise and modular summation. Our conservative calibration simplifies recovery analysis rather than improving their noise efficiency.

\subsection{Coordination and the recovery gap}
Replicated state machines order requests across failures \cite{raft,pbft}. A ledger can prevent independently authorized releases from exceeding a common budget, but cannot reverse an observed disclosure. We therefore make privacy reservations irreversible before reconstruction. ElephantDP \cite{elephant} directly addresses rollback and fork attacks on privacy accounting using trusted execution and state continuity. Our design instead investigates committee-distributed aggregate reconstruction for intermittent IoT workloads, with an irreversible charge for every attempted release. This is a different trust and recovery configuration, not a claim to originate stateful privacy accounting. No public storage of private vectors is required.

\begin{figure*}[t]
\centering\includegraphics[width=0.88\textwidth]{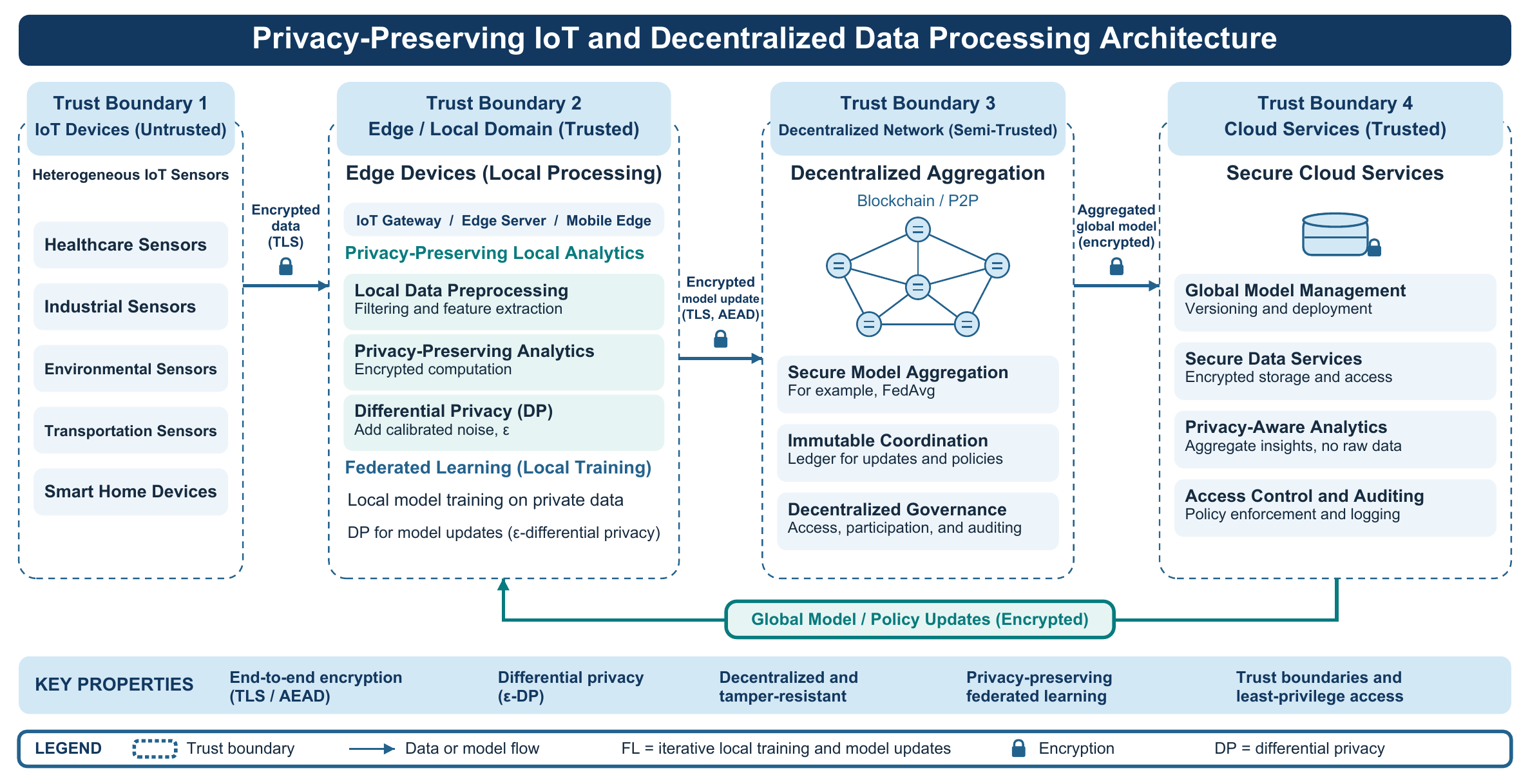}
\caption{Conceptual IoT privacy architecture. This overview illustrates the broader sensing, edge, peer aggregation and optional consumer-service setting. The generic federated learning, blockchain and cloud modules are contextual examples, not required components or security guarantees of \sys. The operative protocol is specified in Fig.~\ref{fig:protocol}.}\label{fig:concept}
\end{figure*}
\section{System and Threat Model}
\subsection{Entities, data and queries}
Consider a deployment with a public roster $\mathcal{D}=\{1,\ldots,N\}$ of enrolled devices or gateways and a set $\mathcal{P}$ of $M$ aggregation peers. A logical query $q$ specifies a time window, a feature schema, a public roster identifier, a contribution bound $B_q$, a dimensionality $d_q$, a deadline $D_q$, and a privacy parameter $m_q$. The query descriptor is committed before local data are examined. The source domain of device $i$ contains observations $X_{i,q}$. For a wearable, these observations may be a set of inertial sensor windows; for a building gateway, they may represent occupancy-related events or environmental measurements. The source domain executes a local function $f_q$ and maps the result to an integer vector $v_i\in\Z^{d_q}$ with $\|v_i\|_2\le B_q$. The intended statistic is
\begin{equation}
 S_q=\sum_{i\in\mathcal D}v_i,\qquad \mu_q=S_q/(NB_q).
\label{eq:sum}
\end{equation}
The denominator is a fixed, public roster size, not a private count inferred from sensor content. For histogram queries, $v_i/B_q$ can encode the normalized distribution of a device's local observations. The use of equal device weight prevents large-volume contributors from dominating the sensitivity bound. If an application needs sample-weighted estimates, a separately bounded count and a separately accounted release are required. This distinction matters when device sampling frequencies differ substantially.

The data plane uses an active committee $A\subseteq\mathcal P$ of $k$ peers. A replicated ledger stores descriptors, reservations, attempts and finalized artifact hashes. Consumers verify signed outputs against their authorization. A cloud service is optional and need not coordinate attempts.

\subsection{Adversary and privacy unit}
The initial threat model assumes authenticated confidential channels, correctly enrolled clients, and semi-honest aggregation peers, at most $f=k-1$ of which may collude within an active committee. The adversary may observe all released values, public metadata, and the state and random coins of corrupt peers. At least one committee peer must remain honest and must use fresh, independent noise. A corrupt device's own data and random coins are not protected from that device. The ledger is assumed to provide a linearizable reservation operation and durable finality; a crash-fault consensus implementation is sufficient only when ledger replicas follow the protocol. Byzantine ledger behavior requires a separate Byzantine fault-tolerant implementation and assumption set.

The protected unit is one enrolled device's entire set of observations for the query window. Adjacent datasets $X\sim X'$ differ in the data at one fixed roster position, with all other positions, query policies and public metadata unchanged. A roster change is not protected by this definition. Participation, link status, packet timing, and device identifiers may remain observable. To make the stated guarantee meaningful, successful queries must include one bounded vector per roster position, with data-independent padding for empty windows and a public admission rule. A physically disconnected device cannot be replaced with an unannounced data-dependent subset: the attempt fails, or a new publicly defined roster is used under a separately accounted query. The proof is conditioned on the public network and scheduling trace being independent of the protected data. Where sensor-dependent communication is necessary, additional privacy mechanisms are needed.

\subsection{Goals and non-goals}
Goals are input confidentiality against fewer than $k$ colluding peers, composable device-level DP, explicit charges for potentially disclosed attempts, and committee recovery within deadlines. Physical capture, Byzantine input manipulation, traffic analysis, denial of service and label correctness are outside scope.

\section{Proposed Framework}
\subsection{Bounded local data processing}
Every descriptor contains a schema and a deterministic clipping rule. For a local feature $x_i=f_q(X_{i,q})$ with dimension $d$, let
\begin{equation}
 y_i = \frac{x_i}{\max(1,\|x_i\|_2)},\quad v_{i,j}=\operatorname{trunc}(B_q y_{i,j}).
\label{eq:clip}
\end{equation}
Truncation is toward zero. Because $\|y_i\|_2\le 1$, truncation cannot increase any component magnitude; hence $\|v_i\|_2\le B_q$. This ordering avoids a subtle error in which clipping a real vector followed by nearest-integer rounding increases its integer norm. The quantization error per coordinate is strictly less than $1/B_q$ after normalization. No intermediate feature is shared with a peer in cleartext. Devices use an encrypted local queue to retain contributions until a query's retry deadline, then delete the cached vector according to the retention policy.

\subsection{Committee selection and attempt identity}
An attempt $a=(q,r)$ binds a logical query and retry counter to a descriptor hash covering roster, schema, noise multiplier, modulus, peers and deadline. A rotating proposer orders eligible peers using public round-trip time, backlog and reachability, never private feature values. Candidates must span independent administrative domains.

Let $\widehat L_p$ be a public estimate of completion time for peer $p$ and $\widehat b_p$ its communication backlog. For candidate committees of fixed cardinality $k$, the scheduling rule is
\begin{equation}
 A^*=\arg\min_{A\in\mathcal A_q}\left(\max_{p\in A}\widehat L_p + \lambda\sum_{p\in A}\widehat b_p\right),
\label{eq:select}
\end{equation}
where $\mathcal A_q$ enforces independent administrative domains, remaining budget, and deadline feasibility. The coefficient $\lambda$ converts backlog to a comparable time cost. For small $M$, enumeration is practical; for larger $M$, a bounded candidate shortlist may be used, with any loss in feasibility measured separately. A scheduler never reduces the number of active peers just to accommodate a deadline because that could alter the assumed collusion threshold.

\begin{figure}[t]
\centering
\resizebox{\columnwidth}{!}{\begin{tikzpicture}[font=\footnotesize,>=Latex, node distance=7mm and 5mm,box/.style={draw=blue!55!black,rounded corners=2pt,align=center,fill=blue!5,minimum height=9mm},arr/.style={->,thick,blue!60!black}]
\node[box,minimum width=61mm] (ledger) {Replicated release ledger\\Reserve $\rho_a$; authorize one attempt};
\node[box,below=of ledger,minimum width=61mm] (clients) {Fixed roster $\mathcal D$\\Local clip, integer encode, split};
\node[box,below left=9mm and -12mm of clients] (p1) {Peer 1\\$U_1+Z_1$};
\node[box,below=9mm of clients] (p2) {Peer 2\\$U_2+Z_2$};
\node[box,below right=9mm and -12mm of clients] (p3) {Peer 3\\$U_3+Z_3$};
\node[box,below=13mm of p2,minimum width=61mm] (out) {Reconstruct only noisy sum\\Verify signatures; finalize hash};
\draw[arr] (ledger)--node[right]{permit} (clients);\draw[arr] (clients.south west)--(p1.north);\draw[arr] (clients)--(p2);\draw[arr] (clients.south east)--(p3.north);
\draw[arr] (p1.south)--(out.north west);\draw[arr] (p2)--(out);\draw[arr] (p3.south)--(out.north east);
\draw[->,dashed,thick] (out.east) -- ++(5mm,0) |- node[pos=.27,right,align=left]{commit\\hash} (ledger.east);
\end{tikzpicture}}
\caption{Operative \sys\ data and control flow for a three-peer committee. Each peer adds its own independent noise before sending its reconstruction share. A replicated ledger is the release authorization authority, not a data collector.}\label{fig:protocol}
\end{figure}
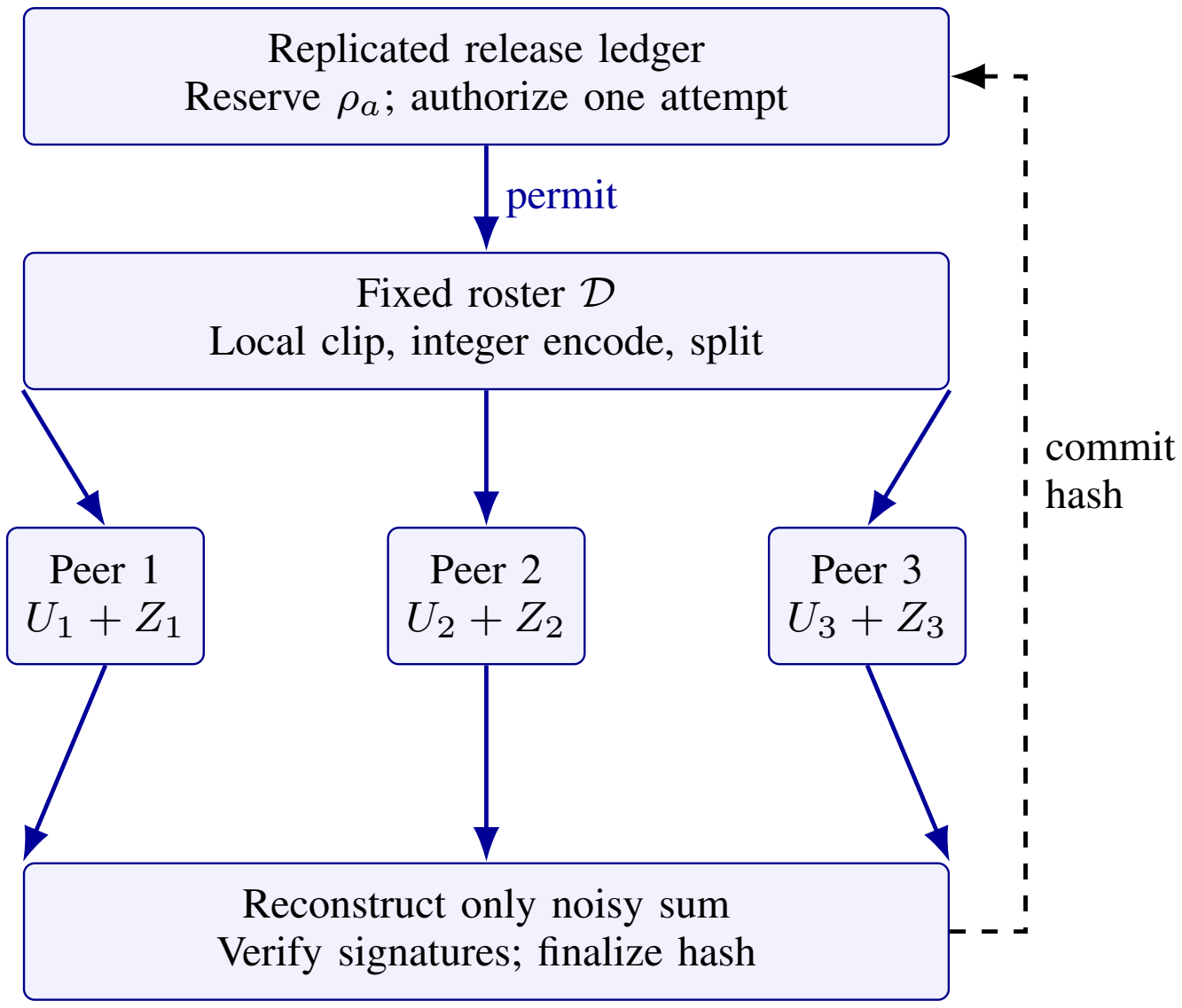

\subsection{Secret sharing and reconstruction}
For a publicly chosen modulus $P$ (e.g., a sufficiently large prime), device $i$ samples $k-1$ independent uniform vectors $s_{i,1},\ldots,s_{i,k-1}\in\Z_P^d$ and sets
\begin{equation}
 s_{i,k}=v_i-\sum_{j=1}^{k-1}s_{i,j}\pmod P.
\label{eq:share}
\end{equation}
Each share is sent to a distinct peer over an authenticated encrypted channel. An attempt-specific nonce and a signed descriptor bind the share to its intended query and peer. Each peer accepts at most one valid share per roster position, sums the shares as $U_j=\sum_i s_{i,j}\bmod P$, and adds an independent integer noise vector $Z_j$ before sending the reconstruction message $W_j=U_j+Z_j\bmod P$. Reconstruction is possible only when every active peer provides a signed $W_j$ for the same roster and attempt. Peers never transmit $U_j$ directly. The designated reconstructing peer or consumer computes
\begin{equation}
 \widetilde S_q=\sum_{j=1}^k W_j\pmod P.
\label{eq:release}
\end{equation}
After signed decoding, a consumer can divide by $NB_q$ and optionally project the answer onto the feasible domain. Projection is post-processing and cannot increase privacy loss. The scheme uses additive all-of-$k$ sharing within each selected committee; it is not a threshold scheme that can reconstruct from an arbitrary subset. Fault tolerance arises at the level of committee replacement rather than from reconstructing incomplete shares. Reusing shares across committees or attempts is prohibited.

\subsection{Privacy reservation and retry semantics}
Each attempt traverses the states \textsc{proposed}, \textsc{reserved}, \textsc{collecting}, \textsc{sealed}, and \textsc{finalized}, or terminates in \textsc{aborted}. A reservation transaction includes the descriptor hash, attempt identifier, and worst-case privacy cost. The ledger atomically checks the remaining budget and prevents duplicate reservation of the same identifier. A peer must verify a durable reservation before accepting reconstruction authorization. A seal certifies that all peers report the same complete public roster and descriptor. Only after this step may peers export noise-bearing reconstruction shares.

A finalized attempt stores a hash of the signed output and its reservation index. Application retransmissions of that exact output are post-processing, not new mechanisms. An attempt that times out without a finalized output is conservatively charged its entire reservation, even if no output was ultimately reconstructed. This deliberately avoids the need to distinguish between a lost message and an observed but unacknowledged result. A new attempt must obtain a fresh reservation, fresh shares and independent noise; it cannot inherit the budget of the previous attempt. The ledger permits at most one finalized output per logical query, but privacy accounting covers all attempts capable of release, including results observed before application finality.

\begin{table}[t]
\caption{Public release state and transition conditions}\label{tab:states}
\centering\small
\begin{tabularx}{\columnwidth}{@{}lX@{}}\toprule
State & Required condition / action\\\midrule
Proposed & Validate descriptor, roster and peer diversity.\\
Reserved & Atomically charge attempt-specific privacy cost.\\
Collecting & Receive exactly one authenticated share per roster position at each peer.\\
Sealed & All peers attest to matching roster and reservation; no plaintext partial sum exported.\\
Finalized & Reconstruct noisy aggregate and commit output hash; replay same artifact only.\\
Aborted & Discard intermediate state; keep privacy charge; retry only with fresh reservation.\\\bottomrule
\end{tabularx}
\end{table}

Client retransmission before sealing reuses the same attempt-specific share; a new attempt regenerates all shares. Each peer must persist its one noise-bearing reconstruction message before export and replay only identical bytes. If that state is lost, the peer aborts the attempt instead of sampling again. Application-level exactly-once delivery does not imply exactly-once disclosure: a result may have been observed even if finalization failed.

\subsection{Resource-aware operation}
A retry is authorized only while deadline and budget remain feasible. If any roster position is unavailable, the attempt aborts. Predefined smaller rosters are possible, but require separate authorization and must not be interpreted as representing the original population. Overlapping windows share a common device privacy account; calendar boundaries do not reset cumulative disclosure.

\section{Privacy and Resource Analysis}
\subsection{Sensitivity and noise mechanism}
For replacement adjacency, only one vector changes. Equation~\eqref{eq:clip} yields
\begin{equation}
 \|S_q(X)-S_q(X')\|_2\le\|v_i-v_i'\|_2\le 2B_q\equiv\Delta_q.
\label{eq:sensitivity}
\end{equation}
Each peer samples an independent vector $G_j\sim\mathcal N(0,\sigma_q^2 I_d)$, with $\sigma_q=m_q\Delta_q$, and sets $Z_j=\operatorname{round}(G_j)$ componentwise. This is an integer-rounded continuous Gaussian, not the discrete Gaussian distribution of \cite{ddgauss}. The distinction is important: privacy is argued by post-processing of a continuous Gaussian whose integer-valued query mean commutes with rounding, rather than by invoking an unproved discrete Gaussian theorem. For a coalition that knows the coins of $k-1$ peers, at least one independently generated noise vector remains unknown.

\begin{proposition}[One-attempt privacy, ideal implementation]
Under the fixed-roster, passive-collusion assumptions, and an ideal independent Gaussian sampler, the adversary's observable attempt transcript satisfies $\rho_a$-zero-concentrated differential privacy (zCDP) \cite{bun} with
\begin{equation}
 \rho_a=\Delta_q^2/(2\sigma_q^2)=1/(2m_q^2).
\label{eq:rho}
\end{equation}
\end{proposition}
\begin{IEEEproof}
Condition on the public trace, coalition's input shares and independent coins. Fewer than $k$ additive shares of any honest client are uniform independently of its value. At the aggregate level, the joint reconstruction messages reveal the noisy sum, together with random masks and coalition-known values; the remaining masks of honest peers are uniform subject to the sum. Thus the coalition's view is simulatable given the public trace, its own state, and the noisy aggregate, assuming no other state is disclosed. Choose one honest noise term $G_h$. Conditional on all other noise terms, the mechanism is an integer-rounded Gaussian with sensitivity bounded by $\Delta_q$, followed by translation and reduction modulo $P$. For an integer sum, $S_q+\operatorname{round}(G_h)=\operatorname{round}(S_q+G_h)$ except at measure-zero ties. The Gaussian mechanism satisfies the zCDP bound in \eqref{eq:rho}; rounding, modular reduction and transcript simulation are post-processing. Averaging over the independently sampled remaining noise cannot worsen the bound. Aborting or withholding the final output according to the fixed public trace similarly does not create a new data-dependent release.\end{IEEEproof}

The proposition assumes an ideal sampler. Finite precision or truncated support requires a validated sampler or statistical distance analysis with additional $\delta$ accounting. Malicious shares, omitted noise and adversarial wraparound are outside the passive model.

\subsection{Composition across failures}
\begin{figure}[t]\centering\includegraphics[width=\columnwidth]{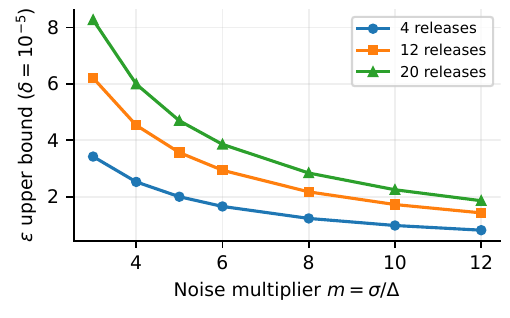}\caption{Analytical zCDP conversion for a fixed device roster at $\delta=10^{-5}$. The release count includes all reservations, not merely finalized outputs.}\label{fig:privacy}\end{figure}

Let $\mathcal T$ be the ordered list of reserved attempts concerning a protected device, and $\rho_{\max}$ the configured ceiling. The ledger admits attempt $a$ only if
\begin{equation}
 \rho_{\mathrm{spent}}+\rho_a\le\rho_{\max},\qquad
 \rho_{\mathrm{spent}}=\sum_{b\in\mathcal T}\rho_b.
\end{equation}
By adaptive composition of zCDP \cite{bun,mironov}, an observable transcript of authorized attempts satisfies $(\epsilon,\delta)$-DP with
\begin{equation}
 \epsilon=\rho_{\mathrm{spent}}+2\sqrt{\rho_{\mathrm{spent}}\ln(1/\delta)}.
\label{eq:epsilon}
\end{equation}
For a target $(\epsilon_*,\delta)$, the corresponding budget is
\begin{equation}
 \rho_{\max}=\left(\sqrt{\ln(1/\delta)+\epsilon_*}-\sqrt{\ln(1/\delta)}\right)^2.
\label{eq:budget}
\end{equation}
Equation~\eqref{eq:epsilon} uses no privacy amplification from subsampling because the roster is public and selected deterministically. The accounting includes partial disclosure, retries and prior overlapping windows. For example, at $m=4$ with four attempts, $\rho=0.125$ and $\epsilon\le2.525$ at $\delta=10^{-5}$ (rounded upward). If a fifth attempt is reserved, its contribution is counted even if it later fails. If a deployment instead permits twenty attempts at $m=8$, then $\rho=0.15625$ and $\epsilon\le2.839$. These are derived examples rather than experimental measurements. Fig.~\ref{fig:privacy} illustrates the dependence on attempt count and multiplier. It also shows why simply adding more noise on failed retries is not a substitute for a common ledger.

\subsection{Error and finite-field decoding}
For each coordinate, independent Gaussian terms yield variance $k\sigma_q^2$ before rounding. Ignoring rounding and modular wraparound, the expected absolute perturbation in the normalized mean is
\begin{equation}
 \mathbb E|\widetilde\mu_{q,j}-\mu_{q,j}|\approx
 \sqrt{2/\pi}\frac{\sqrt{k}\,\sigma_q}{NB_q}.
\label{eq:err}
\end{equation}
The total deterministic rounding contribution is at most $k/(2NB_q)$ per coordinate, and the local quantization contribution is less than $1/B_q$ relative to the original clipped mean. The latter is not a bound on error relative to an unclipped statistic. A smaller roster, larger noise multiplier, or larger committee increases perturbation at a fixed privacy guarantee. The conservative strategy of assigning every peer the full required noise protects against all but one peer colluding, but intentionally sacrifices utility when all peers are honest.

A public modulus must be large enough that signed decoding fails with negligible probability. For $k$ independent noise terms and $d$ coordinates, the union bound on wraparound is at most
\begin{equation}
 2d\exp\left[-\frac{(P/2-NB_q-k/2)^2}{2k\sigma_q^2}\right]
\label{eq:wrap}
\end{equation}
when $P/2>NB_q+k/2$. Here the real Gaussian sum has variance $k\sigma_q^2$ and rounding shifts it by at most $k/2$. The bound concerns utility; modular reduction remains post-processing for privacy. For illustrative design parameters $N\le960$, $B_q=1000$, $d=18$, $k=3$, $m=4$, a prime near $2^{31}$ makes the wraparound term negligible under honest contributions. An implementation must test signed decoding, serialization, modular arithmetic and adversarial overflow separately.

\begin{figure}[t]\centering\includegraphics[width=\columnwidth]{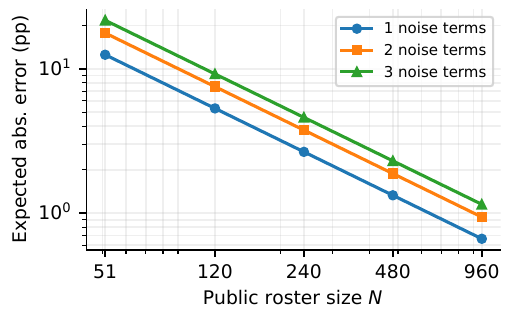}\caption{Analytical Gaussian approximation to absolute coordinate error (percentage points) for $m=4$, $\Delta_q=2B_q$. One, two and three independent noise terms illustrate the cost of conservative noise allocation; the default committee uses three.}\label{fig:error}\end{figure}

\subsection{Communication and availability costs}
With field elements serialized in $b=\lceil\log_2 P/8\rceil$ bytes, each client transmits $kdb$ bytes of share payload per attempt, excluding headers, authentication and retransmissions. Total client payload is $Nkdb$, while reconstruction contributes $kdb$ bytes and ledger metadata scales with the number of attempt descriptors, not the raw stream volume. In the design configuration $N=240$, $d=18$, $b=4$, $k=3$, the share payload is $51{,}840$ bytes. With up to two retries, the worst-case payload is three times this amount before including transport overhead. Small payloads may be dominated by connection setup and authentication; batching multiple authorized queries over persistent channels can amortize that cost but does not combine or reset privacy reservations.

Conditioned on complete roster delivery, if each peer independently completes on time with probability $p$, a fixed committee succeeds with probability $p^k$. With $r$ additional independent feasible attempts, success probability is $1-(1-p^k)^{r+1}$. This optimistic model omits shared-provider outages and time spent on failed attempts.

\section{Evaluation Methodology}\subsection{Research questions and workloads}
RQ1: Does reservation prevent overspending after ambiguous failures? RQ2: How does error scale with roster, attempts and committee size? RQ3: Does committee rotation improve availability at a matched deadline and budget? RQ4: What communication and processing cost is incurred?

The primary wearable workload is WISDM Smartphone and Smartwatch Activity and Biometrics \cite{wisdm}, which contains accelerometer and gyroscope streams from 51 subjects performing 18 activities. Each subject constitutes one logical privacy unit, with phone and watch observations kept within the same domain. The workload definition partitions raw readings into nonoverlapping ten-second windows and maps activity labels to an 18-dimensional normalized histogram per subject. The classifier-based variant uses disjoint public or held-out subjects for training; the ground-truth variant constitutes an oracle-label workload and isolates aggregation error from classification error. To avoid leakage, normalization and classifier fitting must not use evaluation-subject data unless the fitting itself is accounted for. The aggregate of bounded subject histograms serves as the reference for statistical error, whereas raw unbounded counts are a separate reference.

The synthetic workload comprises $N\in\{120,240,480,960\}$ independent devices with 18 categorical states, unequal event rates and site-specific distributions drawn from Dirichlet concentrations $\alpha\in\{0.1,0.5,1.0\}$. These are design choices, not properties of WISDM. Duplicating subjects to inflate the privacy-unit count is prohibited.

\subsection{Testbed and baseline configurations}
The reference deployment comprises five aggregation hosts, emulated clients across three sites, and an ARM gateway subset for energy characterization. The network configuration specifies a 100-Mbit/s site uplink, 20--100 ms RTT and 0--30\% packet loss. The default uses $k=3$ out of $M=5$, 240 devices and a ten-second deadline. Latency includes reservation through signed output, including retries. Device energy is defined in joules and excludes unrelated host activity.

\begin{table}[t]
\caption{Reference deployment and evaluation configuration}\label{tab:config}
\centering\small\begin{tabularx}{\columnwidth}{@{}lX@{}}\toprule
Parameter & Setting\\\midrule
Real privacy units & 51 WISDM subjects\\
Synthetic roster & 120, 240, 480, 960 devices\\
Peer pool / committee & 5 / 3, independent domains assumed\\
Vector / integer scale & $d=18$, $B_q=1000$\\
Noise multiplier & 3, 4, 5, 6, 8, 10, 12\\
Privacy target & $\delta=10^{-5}$; common $\rho$ ceiling\\
Network impairments & 0--30\% loss; 20--100 ms RTT\\
Deadline / retries & 10 s / at most 2 additional attempts\\
Replication & 10 independent trace seeds\\\bottomrule
\end{tabularx}\end{table}

Four baseline configurations share features, deadlines and rosters: \emph{Clear centralized} sends vectors to one collector and returns an exact sum; \emph{Central DP} trusts one collector and adds one full Gaussian noise term with cumulative accounting; \emph{Fixed committee} shares and noises identically to \sys\ without replacement; \emph{Unaccounted retry} replaces committees without durable reservations and is a negative control only. Central DP has a stronger trust assumption, and clear centralized lacks output privacy.

\subsection{Metrics and statistical treatment}
MAE, RMSE and predeclared scalar error are defined against the clipped, quantized reference. Simplex-projected and unprojected estimates are distinct for comparison with \eqref{eq:err}. Availability is the fraction of logical queries finalized by deadline, including failures in the denominator. P95 completion latency conditions on finalized queries; completion rate and time-to-terminal-state include the corresponding failure behavior.

On-wire and application bytes include all attempts, with local feature extraction, share generation and transport distinguished. The event schema includes reservation, collection, seal, reconstruction, observation and finalization. Each new observable output must correspond to a charged reservation, while replay hashes must match. Privacy expenditure comes from the reservation transcript, not membership-inference accuracy.

The comparison protocol specifies paired workload and network seeds. Independent trace seeds or subjects constitute the units of statistical analysis rather than correlated windows. Aggregate-level logs and analysis scripts preserve reproducibility without exposing private observations or cryptographic secrets.

\section{Performance and Privacy Trade-offs}
The following scenario analysis separates system-level availability and latency from the formula-derived privacy and error bounds. Numerical performance scenarios provide a common basis for examining the implications of committee replacement under different network and workload configurations.

\subsection{Release reliability under intermittent connectivity}
\begin{figure}[t]\centering\includegraphics[width=\columnwidth]{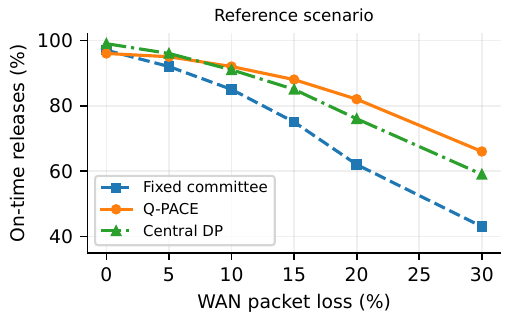}\caption{On-time release rates versus WAN loss in the reference performance scenario (ten-second deadline).}\label{fig:avail}\end{figure}
Fig.~\ref{fig:avail} depicts the comparative availability scenario. At 30\% WAN loss, the scenario assigns 66\% on-time completion to \sys, compared with 43\% for the fixed committee and 59\% for central DP. At zero loss, durable control-plane operations introduce an additional coordination burden. Recovery depends on complete roster reachability, peer independence and remaining budget; shared uplink failure can defeat all committees.

\begin{table}[t]
\caption{Reference performance scenario ($N=240$, 10\% loss)}\label{tab:results}
\centering\small\setlength{\tabcolsep}{4pt}
\begin{tabular}{@{}lrrr@{}}\toprule
Method & On time & P95 (s) & Wire KiB/query\\\midrule
Central DP & 91\% & 1.24 & 53\\
Fixed committee & 85\% & 1.72 & 114\\
\sys & 92\% & 2.08 & 145\\\bottomrule\end{tabular}
\end{table}
Table~\ref{tab:results} characterizes a trade-off in the reference scenario: the seven-percentage-point availability advantage over the fixed committee corresponds to 0.36 s additional tail latency and 31 KiB additional wire traffic per query. The share payload estimate of 50.6 KiB per attempt for $N=240$ does not include acknowledgments, authenticated message envelopes, downlink control, or reconnections. A higher on-wire volume is therefore expected. The cost per successfully finalized query also depends on the number of attempts under identical budget ceilings. Both $\rho$ charged per logical query and aggregate session cost are relevant: a method using more reservations may deplete its budget earlier, even if it completes more queries in the short term.

\subsection{Scaling behavior and tail latency}
\begin{figure}[t]\centering\includegraphics[width=\columnwidth]{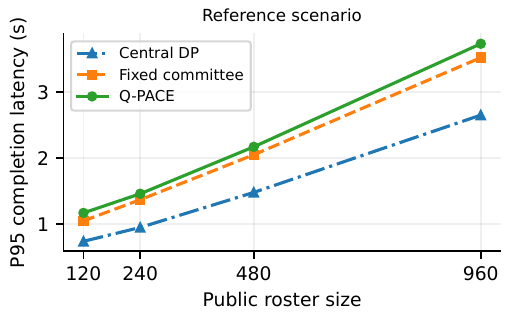}\caption{P95 completion latency in the zero-loss scaling scenario.}\label{fig:latency}\end{figure}
Fig.~\ref{fig:latency} describes a scaling scenario in which larger rosters increase share processing and connection-management costs. The assigned P95 latency for \sys\ increases from 1.17 s at 120 devices to 3.73 s at 960 devices. Independent variation of $N$ and $d$ distinguishes serialization and transport costs from replicated reservation overhead. Persistent connections and authenticated batching preserve the privacy mechanism while reducing potential transport overhead.

\subsection{Privacy--utility sensitivity}
Fig.~\ref{fig:error} highlights small-cohort distortion. At $m=4$ with three noise terms, expected absolute coordinate error is about 21.7, 4.6 and 1.2 percentage points for $N=51,240,960$, respectively, from \eqref{eq:err}. Rare histogram categories may be unusable; coarser predeclared groups offer an alternative when fine-grained estimates lack sufficient precision. Reducing noise through a different collusion assumption requires a revised guarantee.

\subsection{Failure-mode and ablation analysis}
Five failure traces characterize the state machine. A peer failure preceding reconstruction leaves its reservation charged and permits a separately authorized retry. Loss of a consumer acknowledgment after reconstruction creates ambiguity because an observer may already have seen the output. A proposer restart with stale ledger state cannot authorize a duplicate identifier under linearizability. A ledger partition without a consensus quorum prevents new release attempts. Retransmission of a finalized output preserves its artifact hash. These cases distinguish availability of a transaction from the visibility of its output.

For every trace, the specification requires the invariant $\sum_{a\in\mathcal O}\rho_a\le\sum_{a\in\mathcal T}\rho_a\le\rho_{\max}$, where $\mathcal O$ is the set of distinct attempts whose outputs could have been observed. This is a safety property, not a probabilistic success metric. A single counterexample invalidates the proposed implementation until corrected. An ablation that charges only finalized attempts violates the first inequality when an observable result loses its acknowledgment and is not charged. A second ablation that uses fresh noise on replay violates the premise of identical-output retransmission. A third removes topology-aware committee selection while retaining reservations, isolating the performance contribution of scheduling from the privacy mechanism itself.

Consider a concrete analytical trace with $m=4$ and $\rho_{\max}=0.125$. Each reservation costs $0.03125$. If the first attempt reveals a result but loses its acknowledgment, the retry consumes a second reservation. Two later attempts exhaust the budget, whether or not they finalize. A fifth attempt must be rejected even if only two application-level results were delivered. Charging only those two finalized results would incorrectly report $\rho=0.0625$. This trace demonstrates the difference between accounting for observed disclosures and accounting for successful transactions.

\section{Discussion and Limitations}\subsection{Deployment and governance}
Administrative independence cannot be inferred from separate containers or hostnames. Shared credentials or infrastructure may invalidate the noncollusion assumption. A prototype can emulate independent operators for performance, but production requires an audit of ownership, key management, retention and ledger recovery.

A query registry should constrain schemas and dimensionality. Privacy ceilings must cover explicitly defined populations and horizons; a new reporting period cannot erase prior disclosure. Ledger metadata should exclude individual inputs and private share commitments. Hashing low-entropy observations does not anonymize them.

\subsection{Security and methodological limitations}
Malicious clients may violate clipping and peers may omit noise or misreport rosters. The architecture does not implement malicious-secure multiparty computation or Byzantine-safe consensus. Prio-style validity proofs \cite{prio} or verifiable MPC could strengthen it, but require additional assumptions. Encrypted channels and signatures alone do not establish those properties.

The all-of-committee mechanism cannot repair a source device disconnected from all peers. Allowing client subsets requires revised adjacency and metadata analysis. Production must validate finite-precision noise generation, timing leakage, memory erasure, and data independence of failure traces.

Cross-system comparisons with distributed DP depend on matching the privacy unit, collusion assumptions and cumulative budget. A centralized collector and a distributed committee do not provide interchangeable trust guarantees even if their reported statistical error is identical.

\section{Conclusion}
\sys\ couples bounded local features, distributed noise, and a replicated ledger charging every potentially disclosing attempt. Under fixed-roster passive-collusion assumptions, it provides a conservative compositional privacy bound for ambiguous failures. The analytical trade-offs and reference scenarios characterize the relationship between release availability, cumulative privacy expenditure, and communication cost. The central principle is that availability mechanisms must not create unaccounted disclosures. The scope of the guarantees remains bounded by the stated trust, sampling and failure assumptions.

\balance
\bibliographystyle{IEEEtran}
\bibliography{references}
\end{document}